\documentclass{article}

\PassOptionsToPackage{numbers,sort&compress}{natbib}
\usepackage[dblblindworkshop,final]{neurips_2026}
\workshoptitle{Agenthon 2026}

\usepackage[utf8]{inputenc}
\usepackage[T1]{fontenc}
\usepackage[hidelinks]{hyperref}
\usepackage{url}
\usepackage{booktabs}
\usepackage{amsfonts}
\usepackage{amsmath}
\usepackage{amssymb}
\usepackage{amsthm}
\usepackage{nicefrac}
\usepackage{microtype}
\usepackage{xcolor}
\usepackage{graphicx}
\usepackage{multirow}
\usepackage{float}

\allowdisplaybreaks

\newtheorem{proposition}{Proposition}
\newtheorem{lemma}{Lemma}
\newtheorem{corollary}{Corollary}
\theoremstyle{definition}
\newtheorem{definition}{Definition}

\newcommand{\tstar}{\theta^{\star}_{\mathrm{true}}}
\newcommand{\gstar}{\theta^{\star}_{\mathrm{GRPO}}}
\newcommand{\E}{\mathbb{E}}
\DeclareMathOperator{\Var}{Var}
\DeclareMathOperator{\sign}{sign}

\title{One Order, One Vote:\\ How GRPO's Reward Normalization Reweights\\ an Execution Desk, Measured Exactly}

\author{%
  Nilay Tiwari \\
  Carnegie Mellon University \\
  \texttt{nilayt@andrew.cmu.edu}
}

\begin{document}
\maketitle

\begin{abstract}
Reinforcement learning is now used across quantitative finance, from execution and market making to hedging and to the LLM agents that increasingly assist quantitative research, and its most popular modern recipe, Group Relative Policy Optimization (GRPO), standardizes rewards within each training instance before every update. We show that this default quietly changes what a trading desk optimizes. An execution desk that trains one liquidation policy across its order book cares about total, dollar-weighted cost, so large and risky orders should dominate training. GRPO's update is invariant to each order's cost scale: every order gets one vote, much like an inverse-volatility (naive risk-parity) weighting of the book. We make this precise in the Almgren-Chriss model of optimal execution, where the expected cost of any policy, its gradient, its variance, and the optimal schedule are all available in closed form, so we can compute exactly which policy GRPO settles on and what it costs the desk. In a noise-free benchmark where a single schedule model must serve every order, the exact GRPO limit costs the desk $5.0\%$ more than its optimum, and trained GRPO raises total risk-adjusted execution cost by $12.7\%$ (95\% CI $4.6$-$19.6\%$) relative to an unbiased estimator (RLOO). The loss falls on the three most urgent orders, which carry half of the desk's cost, while the average order does no worse. The theory identifies which orders pay (correlation $0.998$, or $0.993$ without the three largest losers); its prediction holds at practical group sizes, though trained GRPO overshoots it on the most urgent orders. With market price noise the effect shrinks to $+2.1\%$ (not significant), in line with the exact prediction of $+2.6\%$. Normalizing once across the whole book removes the effect, and pass/fail execution benchmarks largely neutralize it. Whether execution quality is judged per order or per dollar is a business decision; it should not be made silently by an optimizer default.
\end{abstract}

\section{Introduction}

A modern trading desk rarely trains one model per situation. An execution desk trains one liquidation policy for thousands of client orders; a market maker trains one quoting policy across instruments; a hedging desk trains one deep-hedging policy across an options book \citep{buehler2019deep}; a quant research team fine-tunes one LLM agent across many tasks. Reinforcement learning (RL) is used for all of these \citep{moody2001learning,nevmyvaka2006reinforcement,spooner2018market,hambly2023recent}, and in each the training book is heterogeneous: some instances carry far more money, or far more reward volatility, than others. Practitioners therefore rescale rewards, and Group Relative Policy Optimization (GRPO) \citep{shao2024deepseekmath}, the default algorithm for post-training LLMs and already used for financial reasoning models such as Fin-R1 \citep{liu2025finr1}, builds this in: it z-scores the rewards of each instance before learning from them.

That z-scoring decides \emph{which orders the desk cares about}. The desk's P\&L is dollar-weighted: an order whose costs are ten times larger matters ten times more. GRPO's update is exactly invariant to rescaling any single order's rewards (Proposition~\ref{prop:invariance}), so it optimizes the book as if every order had one vote. Portfolio managers make this choice explicitly, between capital weighting and inverse-volatility or risk-parity weighting \citep{maillard2010properties}; GRPO makes it implicitly, invisibly, and at the expense of the large, urgent orders that dominate P\&L. Machine-learning work has flagged the normalization as a source of bias \citep{liu2025understanding,mroueh2025grpo} and proposed alternatives \citep{hu2025reinforce}, but its consequences could not be measured, because in realistic training neither the true objective nor its gradient is computable.

Optimal execution makes them measurable. In the Almgren-Chriss model \citep{almgren2000optimal}, the optimal liquidation schedule is known in closed form, and for the policy class we use so are the expected cost of any policy, its gradient and its volatility. We can therefore compute exactly where GRPO's training settles, what it costs the desk, and which orders pay. Because each order plays the role of an LLM prompt (Appendix Table~\ref{tab:mapping}), the analysis also speaks to GRPO-trained agents.

\paragraph{Contributions.}
\begin{enumerate}
\item \textbf{What GRPO optimizes for a trading book:} it is blind to order size, weights orders by inverse cost volatility like a naive risk-parity book, is harmless only if the desk's model can serve every order optimally, and otherwise settles near the \emph{median} order at a cost to the desk that can be arbitrarily large (Section~\ref{sec:theory}).
\item \textbf{An exactly solvable execution desk}, in which the desk's optimum and GRPO's limit are computed without simulation (Section~\ref{sec:testbed}).
\item \textbf{What it costs:} with one schedule model for all orders, the exact GRPO limit raises the book's cost by $5.0\%$ over the desk's optimum, and trained GRPO by $12.7\%$ over RLOO, without hurting the average order; the theory identifies which orders pay; normalizing once per book removes the effect (Section~\ref{sec:results}).
\end{enumerate}
The normalization bias itself is known in machine learning; our contribution is to show exactly what it does to a trading book, when it matters, and how much it costs.

\begin{figure}[t]
\centering
\includegraphics[width=\linewidth]{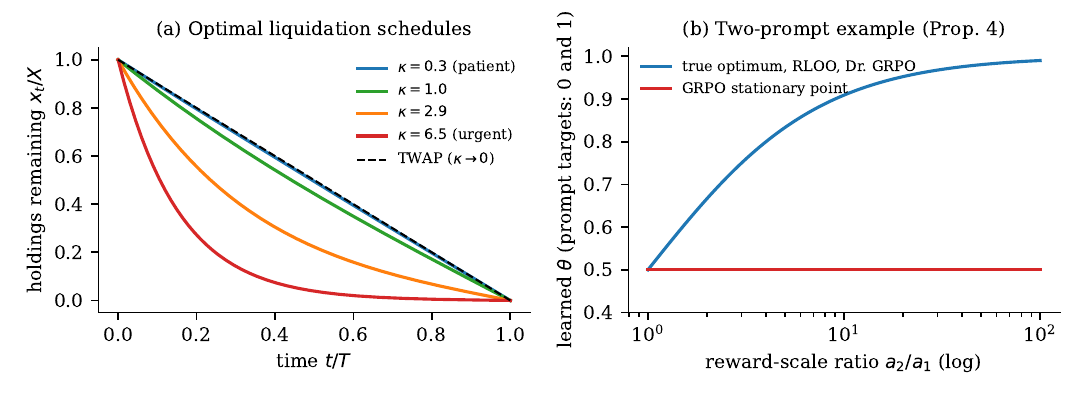}
\caption{\textbf{(a)} Optimal Almgren-Chriss liquidation schedules. The urgency parameter $\kappa$ summarizes the trade-off between market impact and price risk: patient orders ($\kappa$ small) sell almost linearly, like TWAP; urgent orders sell most shares early. A desk model that sees only the clock must choose one compromise schedule for all orders. \textbf{(b)} A two-order book (Proposition~\ref{prop:toy}). Order 1 is best served by $\theta=0$ and order 2 by $\theta=1$; order 2's costs are $a_2/a_1$ times larger. The desk's optimum (also targeted by RLOO and Dr.~GRPO) moves toward the more expensive order; GRPO's stationary point stays at the unweighted compromise.}
\label{fig:concept}
\end{figure}

\section{Background}

\subsection{RL in finance, and why weighting the book matters}

RL learns trading policies from simulated or historical experience. It has been applied to direct trading \citep{moody2001learning}, execution \citep{nevmyvaka2006reinforcement,hendricks2014reinforcement}, market making \citep{spooner2018market} and hedging \citep{buehler2019deep}, and more recently to post-train LLMs for financial reasoning \citep{liu2025finr1}; \citet{hambly2023recent} survey the field. In all of these, one policy is trained across a \emph{book} of instances whose rewards have real units and scales that differ by orders of magnitude, so how an algorithm aggregates learning signals across the book is a portfolio-construction decision in disguise. A book can be weighted by capital, each component contributing in proportion to the money at stake, or by risk, as in risk parity \citep{maillard2010properties}, whose simplest form ignores correlations and weights each component by inverse volatility, and in volatility targeting \citep{moreira2017volatility}. For an execution desk the first corresponds to the desk's P\&L, the sum of implementation shortfalls \citep{perold1988implementation}; the second is closer to client-level execution-quality reporting, which judges orders individually.

\subsection{Optimal execution: the Almgren-Chriss model}

A trader must sell $X$ shares within a horizon $T$, split into $N$ periods of length $\tau=T/N$. Let $x_k$ be the holdings after period $k$ ($x_0=X$, $x_N=0$) and $n_k=x_{k-1}-x_k$ the shares sold in period $k$. Two costs pull in opposite directions \citep{almgren2000optimal}.
\begin{itemize}
\item \textbf{Market impact.} Selling quickly pushes the price down. With linear temporary impact $\eta$, selling $n_k$ shares in time $\tau$ costs $\tfrac{\eta}{\tau}n_k^2$, so spreading trades out is cheaper.
\item \textbf{Price risk.} Unsold shares are exposed to price moves with volatility $\sigma$, contributing variance $\sigma^2\tau x_k^2$ in each period, so holding inventory is risky.
\end{itemize}
A trader with risk aversion $\lambda$ minimizes expected cost plus $\lambda$ times its variance. We use the standard per-trajectory surrogate of this objective, which coincides with it for deterministic schedules; its negative is the reward:
\begin{equation}
r = -\biggl[\,\sum_{k=1}^{N}\frac{\eta}{\tau}\,n_k^2 \;+\; \lambda\sigma^2\tau\sum_{k=1}^{N-1}x_k^2\biggr].
\label{eq:reward}
\end{equation}
We call $-r$ the order's \emph{risk-adjusted execution cost}. The optimal deterministic schedule is
\begin{equation}
x_k^\star = X\,\frac{\sinh\bigl(\kappa(T-t_k)\bigr)}{\sinh(\kappa T)},
\qquad\text{where}\qquad
\frac{2}{\tau^2}\bigl(\cosh\kappa\tau-1\bigr)=\frac{\lambda\sigma^2}{\eta},
\label{eq:ac}
\end{equation}
derived in Appendix~\ref{app:ac}. The single parameter $\kappa\approx\sqrt{\lambda\sigma^2/\eta}$ is the order's \emph{urgency}. When $\kappa\to 0$ (low risk aversion, calm stock, expensive impact) the optimum is the familiar TWAP straight line. When $\kappa$ is large (volatile stock, risk-averse client) the optimum sells most shares immediately (Figure~\ref{fig:concept}a). Orders on a real desk vary in both urgency and size, so both the shape of the ideal schedule and the money at stake vary across the book.

\subsection{How a trading policy is learned, in plain terms}

A \emph{policy} is a parameterized trading rule. Here it maps an order and the clock to a trading rate, and its parameters $\theta$ describe the shape of the schedule. Policy-gradient learning improves the rule by trial and error in simulation, in three steps.
\begin{enumerate}
\item \textbf{Simulate.} For each order in the book, execute it $G$ times with slightly randomized trading (the randomness is how the rule explores alternatives).
\item \textbf{Score.} Compare each simulated execution with the other executions \emph{of the same order}: was it cheaper or more expensive than typical? This comparison is the \emph{advantage}.
\item \textbf{Update.} Nudge $\theta$ toward the trading decisions that produced better-than-typical executions, in proportion to their advantage.
\end{enumerate}
The methods we compare differ only in step 2, the units in which ``better than typical'' is measured. \textbf{RLOO} \citep{kool2019buy,ahmadian2024back} and \textbf{Dr.~GRPO} \citep{liu2025understanding} use \emph{cost units}: saving \$1{,}000 on a large order counts 100 times more than saving \$10 on a small one. \textbf{GRPO} \citep{shao2024deepseekmath} uses \emph{z-score units}: savings are divided by the typical variability of that order's cost, so a one-standard-deviation improvement counts the same on every order.
Formally, with $\bar r_i$ and $\hat s_i$ the mean and standard deviation of the $G$ simulated rewards of order $i$, the advantage of execution $j$ is
\begin{equation}
A^{\mathrm{RLOO}}_{ij}=r_{ij}-\frac{1}{G-1}\sum_{l\neq j}r_{il},
\qquad
A^{\mathrm{Dr.GRPO}}_{ij}=r_{ij}-\bar r_i,
\qquad
A^{\mathrm{GRPO}}_{ij}=\frac{r_{ij}-\bar r_i}{\hat s_i+\epsilon},
\label{eq:advantages}
\end{equation}
and every method updates $\theta$ along
\begin{equation}
\hat g = \frac{1}{nG}\sum_{i=1}^n\sum_{j=1}^G A_{ij}\,\nabla_\theta\log\pi_\theta(\tau_{ij}),
\label{eq:estimator}
\end{equation}
where $\nabla_\theta\log\pi_\theta(\tau_{ij})$ is the direction in parameter space that makes execution $j$ more likely \citep{williams1992simple}. With RLOO, the average update points toward lower \emph{total} expected cost, the desk's natural objective $J(\theta)=\tfrac1n\sum_{i}J_i(\theta)$, where $J_i(\theta)$ is the expected reward of order $i$. The question is where GRPO's z-scored version points instead. (We omit GRPO's clipping and KL terms to isolate the z-scoring.)

\begin{table}[t]
\centering
\small
\caption{Notation at a glance.}
\label{tab:notation}
\begin{tabular}{@{}ll@{}}
\toprule
Symbol & Meaning \\
\midrule
$X,\ \sigma,\ \lambda,\ \eta$ & order size, stock volatility, risk aversion, market-impact coefficient \\
$\kappa$ & order urgency (Eq.~\ref{eq:ac}); small $=$ patient, TWAP-like; large $=$ trade early \\
$N,\ \tau,\ x_k,\ n_k$ & number of periods, period length, shares held after period $k$, shares sold in $k$ \\
$r$ & reward $=$ minus the order's risk-adjusted execution cost (Eq.~\ref{eq:reward}) \\
\midrule
$\theta$ & parameters of the desk's trading rule (shape of the schedule) \\
$s$ & size of the random exploration in simulated trading \\
$G$ & number of simulated executions per order in each update \\
$J_i(\theta)$ & expected reward of order $i$ under rule $\theta$ \\
$\sigma_i(\theta)$ & standard deviation of order $i$'s reward (its \emph{cost volatility}) \\
\midrule
$\tstar$ & the \textbf{desk's optimum}: the rule with the lowest total expected cost \\
$\gstar$ & the \textbf{GRPO limit}: the rule at which GRPO's training stops moving \\
Regret & a rule's expected cost minus the order's ideal Almgren-Chriss cost \\
\bottomrule
\end{tabular}
\end{table}

\section{What GRPO optimizes for a trading book}
\label{sec:theory}

This section states five results. Each is given first in words, then formally; proofs are in Appendix~\ref{app:proofs}.

\subsection{GRPO cannot see order size}

\emph{In words:} scaling up one order's costs, for example by doubling its size, changes nothing in GRPO's update for that order, whereas RLOO's update for it grows in proportion.

\begin{proposition}[Scale blindness]
\label{prop:invariance}
If each order's rewards are rescaled as $r_{ij}\mapsto a_i r_{ij}+c_i$ with $a_i>0$, the GRPO advantages in Eq.~\eqref{eq:advantages} are unchanged (for $\epsilon=0$), while the RLOO and Dr.~GRPO advantages are multiplied by $a_i$.
\end{proposition}

Doubling an order's size roughly quadruples its impact cost, and the desk cares four times as much about executing it well. GRPO hears every order at the same volume.

\subsection{GRPO weights the book by inverse cost volatility}

\emph{In words:} with many simulations per order, GRPO's average update equals the desk's update with each order weighted by $1/\sigma_i$, one over its cost volatility. This is how a volatility-targeting or naive (inverse-volatility) risk-parity allocator weights positions.

\begin{proposition}[Inverse-volatility weighting]
\label{prop:limit}
Let $\hat g_G$ be the GRPO update with $G$ simulations per order and a small stabilizer $\epsilon>0$, and suppose rewards and $\nabla\log\pi_\theta$ have finite fourth moments. As $G\to\infty$, both $\hat g_G$ (almost surely) and its expectation converge to
\begin{equation}
F_\epsilon(\theta)=\frac{1}{n}\sum_{i=1}^n w_i\,\nabla J_i(\theta),
\qquad
w_i=\frac{1}{\sigma_i(\theta)+\epsilon},
\label{eq:target}
\end{equation}
and, if every $\sigma_i>0$, to
\[
F(\theta)=\frac1n\sum_{i=1}^n\frac{\nabla J_i(\theta)}{\sigma_i(\theta)}
\]
as $\epsilon\to0$. RLOO's update converges to the desk's gradient $\nabla J(\theta)$, with equal weights.
\end{proposition}

The weights do two things. They undo each order's cost scale, the counterpart of Proposition~\ref{prop:invariance}. And because an order's cost volatility grows with how badly the current rule fits it, they cap the influence of the orders the rule serves worst: each order pushes the rule with a force of roughly fixed size, however much money it is losing.

Training stops where this weighted update is zero. Because the weights themselves depend on $\theta$, this point is not the minimum of any cost function; it is a balance point, which we call the GRPO limit.

\begin{definition}[Desk optimum and GRPO limit]
The \emph{desk's optimum} $\tstar$ minimizes total expected cost,
\[
\sum_{i=1}^n\nabla J_i(\tstar)=0.
\]
The \emph{GRPO limit} $\gstar$ is where the inverse-volatility-weighted update vanishes:
\[
\sum_{i=1}^n \frac{\nabla J_i(\gstar)}{\sigma_i(\gstar)}=0.
\]
\end{definition}

Both points are computed exactly in our testbed (Appendix~\ref{app:formulas}).

\subsection{When the weighting matters}

\emph{In words:} if the desk's model can execute every order optimally at the same time, weighting is irrelevant. It matters only when the model must compromise between orders.

\begin{proposition}[Harmless when every order can be served]
\label{prop:realizable}
If one rule $\theta^\circ$ is optimal for every order separately ($\nabla J_i(\theta^\circ)=0$ for all $i$), then it is also the GRPO limit and the desk's optimum.
\end{proposition}

A model that observes each order's urgency can come close to this; a model with one participation curve for all orders cannot, which is the normal situation.

\subsection{How far the compromise moves}

To see what the compromise looks like, consider a stylized book in which order $i$ would ideally use rule $c_i$, its cost grows quadratically away from $c_i$, and its cost scale is $a_i$:
\begin{equation}
r_i=-a_i\,(u-c_i)^2,
\qquad
u=\theta+s\,\xi,
\qquad
\xi\sim\mathcal N(0,1).
\label{eq:toy}
\end{equation}

\begin{proposition}[Two orders]
\label{prop:toy}
The desk's optimum is the cost-weighted average $\tstar=\sum_i a_ic_i\big/\sum_i a_i$. The GRPO limit is the unique solution of
\[
\sum_{i}\frac{\theta-c_i}{\sqrt{2s^2+4(\theta-c_i)^2}}=0,
\]
which does not involve the cost scales $a_i$ at all.
\end{proposition}

\begin{corollary}[The cost to the desk is unbounded]
\label{cor:gap}
With two orders, $c_1=0$ and $c_2=D$: the GRPO limit is $D/2$ for any sizes, while the desk's optimum is $\tfrac{a_2}{a_1+a_2}\,D$. GRPO's extra cost for the desk, relative to the cost the optimum already incurs, is
\[
\frac{(a_1-a_2)^2}{4a_1a_2}.
\]
This is zero only for equal sizes and grows without limit as one order dominates.
\end{corollary}

As the second order grows, the desk's optimum moves toward serving it, while GRPO stays halfway (Figure~\ref{fig:concept}b). The larger order pays for the compromise.

\begin{proposition}[The median-order rule]
\label{prop:median}
With an odd number of orders in Eq.~\eqref{eq:toy} and small exploration $s$, the GRPO limit approaches the \emph{median} of the orders' ideal rules $c_i$, whatever their sizes. The desk's optimum is their size-weighted mean.
\end{proposition}

For three equally sized orders with ideal rules $0$, $1$ and $5$, the desk's optimum is $2$ but the GRPO limit is $1.00$ (for $s=0.05$). Even among equal orders, the outlying one gets only one vote. This is why, in our testbed, the orders furthest from the typical schedule, the most urgent ones, are the ones that lose.

\paragraph{Pass/fail benchmarks.} Desks and LLM training alike often use pass/fail rewards, such as ``did the execution finish within a tolerance of its benchmark?'' If an order passes with probability $p_i$, its reward volatility is $\sqrt{p_i(1-p_i)}$, which is at most $0.5$. Pass/fail rewards are therefore already on a common scale, and GRPO's weights differ substantially only for orders that almost always pass or almost always fail. We expect a much smaller effect.

These results concern many simulations per order (large $G$) and where training ends, not how fast; we check convergence empirically.

\section{An exactly solvable execution desk}
\label{sec:testbed}

\paragraph{The desk's trading rule.} In each period the rule sells a fraction $a_k$ of the shares still held, $n_k=x_{k-1}a_k$, and sells everything left in the final period. The planned fraction is $m_k=\theta^\top\phi(t_k,\text{order})$, a linear function of features of the clock and the order; the executed fraction adds a little exploration, $a_k=m_k+s z_k$ with $z_k\sim\mathcal N(0,1)$ and $s=0.05$. The rule is a pre-computed participation schedule: it depends on the clock and the order, not on realized prices.

\paragraph{Everything is exact.} Because the random fractions are independent across periods, the expected cost of any rule and its gradient have closed forms (Lemma~\ref{lem:moments}), and so does the volatility of an order's cost, which sets GRPO's weights (Lemma~\ref{lem:variance}); both are stated in Appendix~\ref{app:formulas}. We can therefore compute the desk's optimum and the GRPO limit without any simulation, and check training against them.

\paragraph{The order book.} We fix a book of 16 orders drawn at random (Appendix Table~\ref{tab:instances}): sizes from $0.5$ to $2$, volatilities from $10\%$ to $60\%$, and risk aversion and impact spanning two and one orders of magnitude. Urgencies range from $\kappa=0.27$, close to TWAP, to $6.5$, a very front-loaded schedule, and the orders' cost volatilities differ by a factor of $55$. The ideal schedule of an order depends only on its urgency $\kappa$, so what the desk's model observes decides whether one rule can serve every order:
\begin{itemize}
\item \textbf{Urgency-aware model} ($\phi_\kappa$): sees each order's urgency, so one rule can nearly fit every order.
\item \textbf{Clock-only model} ($\phi_1$): one participation curve for all orders, like a desk-wide VWAP-style template.
\item \textbf{Raw-characteristics model} ($\phi_2$): sees size, volatility, risk aversion and impact, but not the nonlinear combination $\kappa$ that determines the ideal schedule.
\end{itemize}
Exact feature definitions are in Appendix~\ref{app:formulas}.

\paragraph{Checks and training.} Seven tests confirm the testbed against Monte Carlo, finite differences and the analytic optimum (Appendix Table~\ref{tab:tests}). We train with $G=16$ simulated executions per order, all 16 orders in every update, 1{,}500 updates and 5 seeds, and report 95\% confidence intervals across seeds. Performance is measured by \emph{regret}: expected cost above each order's ideal Almgren-Chriss cost, averaged over the book.

\section{Results}
\label{sec:results}

We report five findings. Each begins with the takeaway.

\subsection*{Finding 1: GRPO is harmless when the model can serve every order, and costly when it cannot}

With the urgency-aware model, the GRPO limit and the desk's optimum have the same regret ($0.0243$ versus $0.0245$, within numerical tolerance), and all three methods train to statistically indistinguishable results (Table~\ref{tab:main}, top), as Proposition~\ref{prop:realizable} predicts. With the clock-only model, the theory predicts that the GRPO limit is $18\%$ worse than the desk's optimum (regret $0.0608$ versus $0.0515$). Training confirms the direction and overshoots the size: GRPO ends at $0.079$, against $0.055$ for RLOO and $0.057$ for Dr.~GRPO (Table~\ref{tab:main}, bottom). The prediction is not only asymptotic: the exact stationary point of GRPO's expected update at $G=16$ lies within $2\times10^{-4}$ of the large-$G$ limit and has the same regret ($0.061$); at $G=4$ it moves by only $0.006$. The gap to trained GRPO ($0.079$, seed interval $[0.059, 0.099]$) is therefore not a finite-group bias; it reflects training dynamics, which a fixed-point analysis does not model.

\begin{table}[t]
\centering
\small
\caption{Regret over the 16-order book (5 seeds). When the model can serve every order, all methods agree. When it cannot, GRPO lands on a worse rule, as the GRPO limit predicts.}
\label{tab:main}
\begin{tabular}{@{}llcc@{}}
\toprule
Desk model & Method or reference & Regret & 95\% CI \\
\midrule
\multirow{5}{*}{Urgency-aware}
 & RLOO & 0.0278 & [0.0254, 0.0302] \\
 & Dr.~GRPO & 0.0263 & [0.0251, 0.0275] \\
 & GRPO & 0.0269 & [0.0243, 0.0296] \\
 \cmidrule(l){2-4}
 & Desk optimum $\tstar$ & 0.0245 & - \\
 & GRPO limit $\gstar$ (predicted) & 0.0243 & - \\
\midrule
\multirow{5}{*}{Clock-only}
 & RLOO & 0.0549 & [0.0516, 0.0581] \\
 & Dr.~GRPO & 0.0570 & [0.0498, 0.0643] \\
 & GRPO & \textbf{0.0790} & [0.0589, 0.0992] \\
 \cmidrule(l){2-4}
 & Desk optimum $\tstar$ & 0.0515 & - \\
 & GRPO limit $\gstar$ (predicted) & 0.0608 & - \\
\bottomrule
\end{tabular}
\end{table}

\subsection*{Finding 2: GRPO raises the book's cost while improving the typical order}

Table~\ref{tab:desk} translates the clock-only results into execution costs. The three most urgent orders carry $51\%$ of the book's ideal cost. The exact GRPO limit already costs the book $5.0\%$ more than the desk's optimum. After training, the book pays $58.0\%$ above its ideal cost under GRPO, against $40.4\%$ under RLOO, so \textbf{trained GRPO raises total execution cost by 12.7\%} (95\% CI $4.6$-$19.6\%$, paired bootstrap over seeds). Yet the average order is no worse off under GRPO ($44.1\%$ versus $46.5\%$ above its own ideal, overlapping intervals), and 11 of 16 orders improve. GRPO optimizes the typical order at the expense of the book: one order, one vote instead of one dollar, one vote.

\begin{table}[t]
\centering
\small
\caption{The desk's view (clock-only model, 5 seeds). Costs are risk-adjusted execution costs relative to each order's ideal Almgren-Chriss cost; brackets are 95\% paired-bootstrap intervals over seeds. The book's total cost rises by 12.7\% [4.6, 19.6] under GRPO.}
\label{tab:desk}
\begin{tabular}{@{}lcc@{}}
\toprule
Clock-only model, 16 orders & RLOO & GRPO \\
\midrule
Book's total cost above ideal (dollar-weighted) & $+40.4\%$ {\scriptsize[38.9, 41.8]} & $+58.0\%$ {\scriptsize[48.0, 66.6]} \\
Average order's cost above its ideal (order-weighted) & $+46.5\%$ {\scriptsize[41.1, 52.0]} & $+44.1\%$ {\scriptsize[40.3, 47.7]} \\
Orders better off than under the other method & 5 & 11 \\
\midrule
Order 14 (urgency $6.5$, 17\% of book cost) & $+52\%$ {\scriptsize[38, 70]} & $+127\%$ {\scriptsize[97, 150]} \\
Order 12 (urgency $5.0$, 15\% of book cost) & $+29\%$ {\scriptsize[19, 41]} & $+83\%$ {\scriptsize[61, 100]} \\
Order 13 (urgency $2.9$, 18\% of book cost) & $+11\%$ {\scriptsize[9, 15]} & $+34\%$ {\scriptsize[23, 43]} \\
\bottomrule
\end{tabular}
\end{table}

\subsection*{Finding 3: The theory predicts exactly which orders pay}

\begin{figure}[t]
\centering
\includegraphics[width=0.85\linewidth]{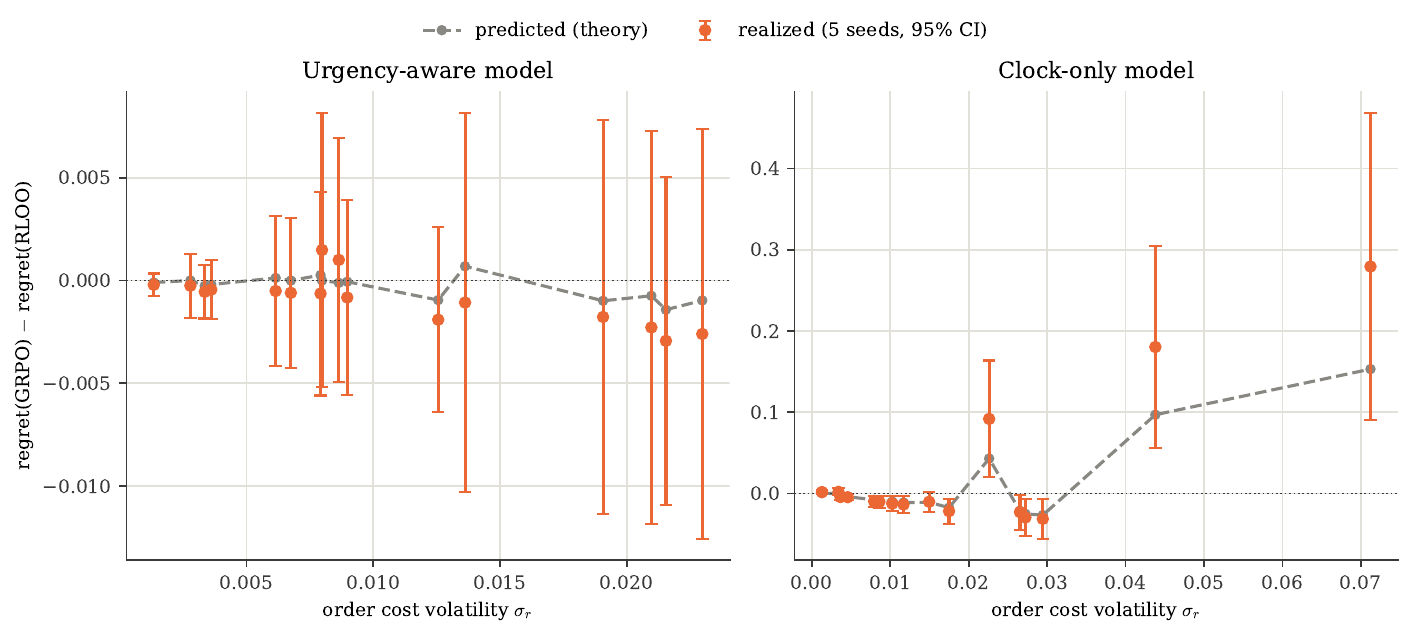}
\caption{Per-order regret of GRPO minus RLOO against the order's cost volatility: predicted from the theory (dashed) and realized in training (5 seeds, 95\% CI). Left: urgency-aware model, flat at zero. Right: clock-only model, where the highest-volatility, most urgent orders pay.}
\label{fig:sigma}
\end{figure}

Figure~\ref{fig:sigma} (and Appendix Table~\ref{tab:perinst}) compare, order by order, the predicted and realized difference between GRPO and RLOO. The three most urgent orders lose $2.4$-$3.0\times$ as much under GRPO; most other orders gain. Across the 16 orders, realized and predicted differences are highly correlated ($0.998$; still $0.993$ without the three most urgent orders): the theory identifies who pays. The size is not a constant multiple, however. On the orders that gain, realized differences are $1.1$-$1.25\times$ the prediction (slope $1.2$ without the three losers); on the three losers they are $1.8$-$2.1\times$. The large-$G$ theory therefore captures the pattern well and the gainers' size closely, but trained GRPO overshoots the prediction on the most urgent orders (see Finding~1 on training dynamics). The mechanism is the median-order rule: a single participation curve must compromise between patient orders and urgent ones; the desk's objective tilts it toward the expensive urgent orders, and GRPO removes that tilt. Order 15 shows the role of volatility: it is fairly urgent but has the lowest cost volatility, so GRPO weights it heavily and it barely loses.

\subsection*{Finding 4: GRPO pursues an inverse-volatility objective, and a desk can switch it off or on}

Judged by volatility-adjusted regret, $\tfrac1n\sum_i \mathrm{regret}_i/\sigma_i$ with each $\sigma_i$ evaluated at the policy being judged, the analogue of judging a book by risk-adjusted rather than dollar performance, the ranking reverses: GRPO is best ($2.39$ against $2.81$ for RLOO), and the GRPO limit beats the desk's optimum ($2.51$ against $2.74$; Table~\ref{tab:mech}). GRPO does well at an objective the desk never chose. Two changes isolate the cause. Dividing all rewards by a single \emph{book-level} standard deviation, as in REINFORCE++ \citep{hu2025reinforce}, keeps the noise reduction but preserves relative order sizes; its regret ($0.0562$) matches RLOO, not GRPO. Conversely, RLOO with explicit order weights frozen at $1/\sigma_i(\gstar)$ reproduces the \emph{predicted} shift: its regret ($0.066$) lands near the GRPO limit ($0.061$), not near trained GRPO ($0.079$). The weighting is therefore a choice a desk can make on purpose. On GRPO's own metric, frozen-weight RLOO also moves toward GRPO ($2.59$), while book-level normalization moves the other way ($2.97$), confirming that it targets the dollar-weighted objective.

\begin{table}[t]
\centering
\small
\caption{Switching the effect off and on (5 seeds). Book-level normalization behaves like RLOO; explicit $1/\sigma_i$ weights move RLOO toward GRPO. Under volatility-adjusted regret the ranking reverses.}
\label{tab:mech}
\begin{tabular}{@{}lcc@{}}
\toprule
Clock-only model & Regret (95\% CI) & Volatility-adjusted regret \\
\midrule
RLOO & 0.0549 [0.0516, 0.0581] & 2.81 \\
Dr.~GRPO & 0.0570 [0.0498, 0.0643] & 2.83 \\
GRPO & 0.0790 [0.0589, 0.0992] & \textbf{2.39} \\
\midrule
RLOO with book-level normalization & 0.0562 [0.0522, 0.0603] & 2.97 \\
RLOO with order weights $1/\sigma_i$ & 0.0658 [0.0548, 0.0767] & 2.59 \\
\midrule
Desk optimum $\tstar$ & 0.0515 & 2.74 \\
GRPO limit $\gstar$ & 0.0608 & 2.51 \\
\bottomrule
\end{tabular}
\end{table}

\subsection*{Finding 5: The effect is robust, except where rewards share a common scale}

The effect persists with the raw-characteristics model and with a neural-network rule tuned per method (median regret $0.062$ for GRPO versus $0.053$ for RLOO over 20 seeds; 95\% CI of the difference $[0.005, 0.012]$); a bigger model lacks information about the order, not capacity. With only $G=4$ simulations per order, seed noise exceeds the predicted effect. Appendix Table~\ref{tab:robust} summarizes all checks.

Market price noise adds a volatility component that varies less across orders, so GRPO's weights become more equal and the effect shrinks: the exact limit predicts $+2.6\%$ total cost, and trained GRPO (10 seeds, 3{,}000 steps) shows $+2.1\%$ ($[-1.1, 5.5]$), consistent with the prediction but no longer significant. Pass/fail rewards are on a common scale by construction, leaving little for z-scoring to change (Appendix Table~\ref{tab:binary}). GRPO remains attractive in practice because its update is the least noisy estimate of its own target (Appendix Figure~\ref{fig:cos}): z-scoring reduces noise, but toward a different objective.

\section{Implications for quantitative finance}

\paragraph{Every RL training choice is a portfolio decision.} Z-scoring rewards per instance, by GRPO or by hand-rolled per-instrument normalization, turns a dollar-weighted objective into a volatility-weighted one, and for an execution desk sacrifices the large, urgent orders that dominate P\&L. Neither weighting is wrong in itself. Client-level execution-quality reporting evaluates orders individually, which argues for equal votes; the desk's P\&L argues for dollar weighting. If dollars matter, use an unnormalized method (RLOO or Dr.~GRPO) or normalize once per book, which keeps the noise reduction without the reweighting. If orders should count differently, weight them explicitly. The problem is making the choice by accident.

\paragraph{Beyond execution.} The two ingredients, heterogeneous reward scales and a model that cannot serve every instance optimally, are the norm in finance. A market maker trained across instruments of different volatility, a hedging policy trained across an options book, or a multi-asset trading policy will all be pulled toward the median instrument under GRPO. So will LLM agents for quantitative research trained with GRPO on graded rewards such as backtest P\&L: tasks with large, volatile rewards are silently down-weighted. With pure pass/fail verifiers the effect should be modest; we state this as a hypothesis for LLM training rather than a result.

\paragraph{Limitations.} The desk's rule is a pre-computed schedule and the impact model is linear, which is what makes the problem exactly solvable; costs are risk-adjusted costs in model units, the book is synthetic, headline numbers use the noise-free reward, and trained GRPO overshoots its predicted stationary point on the most urgent orders. Appendix~\ref{app:limits} discusses these points.

\section{Conclusion}
GRPO's per-instance normalization gives every order an equal vote. In an execution desk where the true objective is known exactly, this is predictable, harmless when the desk's model can serve every order, and costly when it cannot: it raises the book's total execution cost while improving the typical order, and the urgent, expensive orders pay. As reinforcement learning and GRPO-trained agents spread through quantitative finance, the weighting of the training book should be a deliberate decision, made with the same care as the weighting of a portfolio.

\appendix

\makeatletter
\g@addto@macro\normalsize{%
  \setlength\abovedisplayskip{9pt plus 2pt minus 2pt}%
  \setlength\belowdisplayskip{9pt plus 2pt minus 2pt}%
  \setlength\abovedisplayshortskip{5pt plus 2pt}%
  \setlength\belowdisplayshortskip{7pt plus 2pt minus 2pt}}
\makeatother
\normalsize
\setlength{\jot}{5pt}

\section{Related work}
\label{app:related}
Reinforcement learning for trade execution has a long history \citep{nevmyvaka2006reinforcement}, including direct extensions of the Almgren-Chriss framework \citep{hendricks2014reinforcement}; these works ask whether RL can match or improve on the analytic solution. We instead use the analytic solution as a measuring instrument for a property of a policy-gradient estimator. On the estimator side, leave-one-out baselines go back to \citet{kool2019buy} and were revisited for LLM training by \citet{ahmadian2024back}; GRPO was introduced by \citet{shao2024deepseekmath}, and \citet{liu2025understanding} analyzed its normalization and proposed Dr.~GRPO. Our proxy-reward pilot (Appendix~\ref{app:goodhart}) relates to work on reward overoptimization \citep{gao2023scaling}.

\section{Derivation of the Almgren-Chriss schedule}
\label{app:ac}
For a deterministic schedule the reward~\eqref{eq:reward} is
\[
r=-\biggl[\,\sum_{k}\frac{\eta}{\tau}(x_{k-1}-x_k)^2+\lambda\sigma^2\tau\sum_k x_k^2\biggr].
\]
Setting the derivative with respect to an interior $x_k$ to zero gives
\[
\frac{\eta}{\tau}\bigl(2x_k-x_{k-1}-x_{k+1}\bigr)+\lambda\sigma^2\tau\,x_k=0
\quad\Longleftrightarrow\quad
x_{k-1}-2x_k+x_{k+1}=\frac{\lambda\sigma^2\tau^2}{\eta}\,x_k .
\]
This linear recurrence has solutions
\[
x_k=A\sinh\bigl(\kappa(T-t_k)\bigr)+B\cosh\bigl(\kappa(T-t_k)\bigr),
\qquad\text{with}\qquad
2(\cosh\kappa\tau-1)=\frac{\lambda\sigma^2\tau^2}{\eta}.
\]
The boundary conditions $x_N=0$ and $x_0=X$ give $B=0$ and $A=X/\sinh(\kappa T)$, which is Eq.~\eqref{eq:ac}. The objective is strictly concave in the schedule, so this is the unique optimum. As $\tau\to0$, $\kappa\to\sqrt{\lambda\sigma^2/\eta}$; as $\kappa\to0$, $x_k\to X(1-t_k/T)$, the TWAP schedule.

\section{Exact formulas and computational details}
\label{app:formulas}

\paragraph{Features.}
\begin{align*}
\phi_\kappa &= \bigl[\,1,\ t/T,\ (t/T)^2,\ \kappa T,\ \kappa T\cdot t/T\,\bigr],\\
\phi_1 &= \bigl[\,1,\ t/T,\ (t/T)^2\,\bigr],\\
\phi_2 &= \bigl[\,1,\ t/T,\ (t/T)^2,\ \log\sigma,\ \log\lambda,\ \log\eta\,\bigr].
\end{align*}
The neural rule is a $2\times64$ tanh MLP of $t/T$. Orders are drawn with $X\sim U[0.5,2]$, $\sigma\sim U[0.1,0.6]$, and $\lambda\in[0.1,10]$, $\eta\in[0.01,0.1]$ log-uniform (seed 777), with $N=20$ and $T=1$.

\begin{lemma}[Exact expected cost]
\label{lem:moments}
For $k=1,\dots,N-1$,
\begin{align*}
\E[x_k^2] &= X^2\prod_{j\le k}\bigl((1-m_j)^2+s^2\bigr),\\
\E[n_k^2] &= \E[x_{k-1}^2]\,\bigl(m_k^2+s^2\bigr),
\end{align*}
with $\E[x_0^2]=X^2$, while the final trade sells the remainder:
\[
n_N=x_{N-1},\qquad \E[n_N^2]=\E[x_{N-1}^2],\qquad x_N=0.
\]
Hence $J_i(\theta)=\E[r]$ follows in closed form from Eq.~\eqref{eq:reward}, differentiable in $\theta$ for any mean function, including a neural network.
\end{lemma}

Let
\[
c=\frac{\eta}{\tau},\qquad q=\lambda\sigma^2\tau,\qquad B_k=(1-a_k)^2,\qquad H_k=c\,a_k^2+q\,B_k.
\]

\begin{lemma}[Exact cost volatility]
\label{lem:variance}
Define
\[
Z_N=c,\qquad Z_k=H_k+B_k\,Z_{k+1}\quad\text{for } k=N-1,\dots,1,
\]
so that the execution cost is $X^2Z_1$. Because $a_k$ is independent of $Z_{k+1}$,
\begin{align*}
\E[Z_k]&=\E[H_k]+\E[B_k]\,\E[Z_{k+1}],\\
\E[Z_k^2]&=\E[H_k^2]+2\,\E[H_kB_k]\,\E[Z_{k+1}]+\E[B_k^2]\,\E[Z_{k+1}^2],
\end{align*}
where each expectation on the right is a Gaussian moment of order at most four. Hence
\[
\Var(r)=X^4\bigl(\E[Z_1^2]-\E[Z_1]^2\bigr).
\]
With the zero-mean price-noise term $-\sum_k\sigma\sqrt\tau\,\xi_kx_k$ in the reward, $\Var(r)$ gains $\sigma^2\tau\sum_{k=1}^{N-1}\E[x_k^2]$.
\end{lemma}

\paragraph{Computing the GRPO limit.} We alternate: compute each $\sigma_i$ at the current $\theta$ with Lemma~\ref{lem:variance}; maximize $\sum_iJ_i/\sigma_i$ over $\theta$ with the weights frozen, using the exact objective; repeat (8 outer iterations of 400 inner steps). An earlier version that estimated $\sigma_i$ by $10^4$-rollout Monte Carlo gave the same regret at $\gstar$ to within $0.1\%$. The desk optimum $\tstar$ is found by gradient ascent on the exact objective, so regrets within about $3\times10^{-4}$ of it are numerically indistinguishable.

\paragraph{Training details.} Adam with learning rate $0.05$ (linear rules), 1{,}500 steps, gradient-norm clipping at 5, initialization near TWAP. All estimators are on-policy and use Eq.~\eqref{eq:estimator}. Reported runs exclude price noise unless stated.

\section{Proofs}
\label{app:proofs}

\begin{proof}[Proof of Proposition~\ref{prop:invariance}]
Under $r_{ij}\mapsto a_ir_{ij}+c_i$, the group mean becomes $a_i\bar r_i+c_i$ and the group standard deviation becomes $a_i\hat s_i$. Hence $(r_{ij}-\bar r_i)/\hat s_i$ is unchanged, while $r_{ij}-\bar r_i$ and the leave-one-out difference are multiplied by $a_i$.
\end{proof}

\begin{proof}[Proof of Proposition~\ref{prop:limit}]
Fix order $i$ and $\epsilon>0$, and write
\[
\psi_j=\nabla\log\pi_\theta(\tau_{ij}),\qquad
U_G=\frac1G\sum_{j=1}^G r_{ij}\,\psi_j,\qquad
V_G=\frac1G\sum_{j=1}^G\psi_j.
\]
The contribution of group $i$ to Eq.~\eqref{eq:estimator} is
\[
Y_G=\frac{U_G-\bar r_i\,V_G}{\hat s_i+\epsilon}.
\]

\emph{Almost-sure limit.} By the strong law of large numbers,
\[
U_G\to\E[r\psi]=\nabla J_i,\qquad V_G\to\E[\psi]=0,\qquad \bar r_i\to J_i,\qquad \hat s_i\to\sigma_i
\]
almost surely. The map $(u,v,m,s)\mapsto(u-mv)/(s+\epsilon)$ is continuous on $s\ge0$, so $Y_G\to\nabla J_i/(\sigma_i+\epsilon)$ almost surely.

\emph{Expectations.} Since $\hat s_i\ge0$,
\[
|Y_G|\le\epsilon^{-1}\bigl(|U_G|+|\bar r_i|\,|V_G|\bigr).
\]
By Jensen's inequality, $\E|U_G|^2\le\E|r\psi|^2$, and by Cauchy-Schwarz,
\[
\E\bigl[\bar r_i^2\,|V_G|^2\bigr]
\;\le\;\bigl(\E\,\bar r_i^4\bigr)^{1/2}\bigl(\E|V_G|^4\bigr)^{1/2}
\;\le\;\bigl(\E\,r^4\bigr)^{1/2}\bigl(\E|\psi|^4\bigr)^{1/2}.
\]
All of these are finite and independent of $G$ by the moment assumption. Hence $\sup_G\E|Y_G|^2<\infty$, so $(Y_G)$ is uniformly integrable and $\E[Y_G]\to\nabla J_i/(\sigma_i+\epsilon)$. Averaging over orders gives Eq.~\eqref{eq:target}.

\emph{Removing the stabilizer.} If $\sigma_i>0$, then $\nabla J_i/(\sigma_i+\epsilon)\to\nabla J_i/\sigma_i$ as $\epsilon\downarrow0$. Note that the limits are taken in this order (first $G\to\infty$, then $\epsilon\downarrow0$); without $\epsilon$, $1/\hat s_i$ need not be integrable at finite $G$.
Under the Gaussian policy of Section~\ref{sec:testbed}, rewards and scores are polynomials in Gaussian variables, so all moments are finite and the assumption holds.
\end{proof}

\begin{proof}[Proof of Proposition~\ref{prop:realizable}]
If $\nabla J_i(\theta^\circ)=0$ for all $i$, then $\sum_iw_i\nabla J_i(\theta^\circ)=0$ for any weights.
\end{proof}

\begin{proof}[Proof of Proposition~\ref{prop:toy}]
Let $d_i=\theta-c_i$, so $u-c_i\sim\mathcal N(d_i,s^2)$. Then
\[
J_i=-a_i\bigl(d_i^2+s^2\bigr),\qquad \nabla J_i=-2a_id_i,
\]
so $\sum_i\nabla J_i=0$ gives $\tstar=\sum_ia_ic_i\big/\sum_ia_i$. For $v\sim\mathcal N(d,s^2)$, $\Var(v^2)=4d^2s^2+2s^4$, so
\[
\sigma_i=a_i\,s\,\sqrt{4d_i^2+2s^2}.
\]
The GRPO condition $\sum_i\nabla J_i/\sigma_i=0$ becomes
\[
\sum_i \frac{d_i}{\sqrt{2s^2+4d_i^2}}=0,
\]
in which the $a_i$ cancel. Each term is strictly increasing in $\theta$, so the solution is unique.
\end{proof}

\begin{proof}[Proof of Corollary~\ref{cor:gap}]
With $c_1=0$ and $c_2=D$, the function $g(d)=d/\sqrt{2s^2+4d^2}$ is odd, so $g(\theta)+g(\theta-D)=0$ at $\theta=D/2$, and this root is unique by Proposition~\ref{prop:toy}. The true objective satisfies
\[
-\sum_iJ_i(\theta)=\sum_ia_i(\theta-c_i)^2+s^2\sum_ia_i=(a_1+a_2)(\theta-\tstar)^2+\text{const},
\]
so the excess cost at $\theta=D/2$ is
\[
(a_1+a_2)\Bigl(\frac D2-\frac{a_2D}{a_1+a_2}\Bigr)^2=\frac{D^2(a_1-a_2)^2}{4(a_1+a_2)}.
\]
The optimum's own excess cost is
\[
\sum_ia_i(\tstar-c_i)^2
=a_1\Bigl(\frac{a_2D}{a_1+a_2}\Bigr)^2+a_2\Bigl(\frac{a_1D}{a_1+a_2}\Bigr)^2
=\frac{a_1a_2D^2}{a_1+a_2},
\]
so the ratio is
\[
\frac{(a_1-a_2)^2}{4a_1a_2},
\]
which grows without bound as $a_2/a_1\to\infty$ or $a_2/a_1\to0$.
\end{proof}

\begin{proof}[Proof of Proposition~\ref{prop:median}]
The GRPO condition is
\[
\sum_i g_s(\theta-c_i)=0,\qquad\text{with}\qquad g_s(d)=\frac{d}{\sqrt{2s^2+4d^2}},
\]
which is increasing and converges pointwise to $\tfrac12\sign(d)$ as $s\to0$. Let $m$ be the median of the $c_i$ (distinct targets, $n$ odd). For any $\theta<m$, at least $(n+1)/2$ terms have $\theta-c_i<0$, so the limit of the sum is at most $-\tfrac12$; symmetrically it is at least $\tfrac12$ for $\theta>m$. Since each stationary point $\theta_s$ is the unique root of an increasing function, $\theta_s\to m$.
\end{proof}

\begin{proof}[Proof of Lemma~\ref{lem:moments}]
For $k=1,\dots,N-1$, holdings evolve as $x_k=x_{k-1}(1-a_k)$, so $x_k=X\prod_{j\le k}(1-a_j)$ with independent factors. Hence
\[
\E[x_k^2]=X^2\prod_{j\le k}\E\bigl[(1-a_j)^2\bigr]=X^2\prod_{j\le k}\bigl((1-m_j)^2+s^2\bigr).
\]
Since $n_k=x_{k-1}a_k$ and $a_k$ is independent of $x_{k-1}$,
\[
\E[n_k^2]=\E[x_{k-1}^2]\,\E[a_k^2]=\E[x_{k-1}^2]\,\bigl(m_k^2+s^2\bigr).
\]
In the final period $a_N=1$ deterministically, so $n_N=x_{N-1}$ and $x_N=0$. These expressions depend on $\theta$ only through the means $m_k$, so they hold for any differentiable mean function.
\end{proof}

\begin{proof}[Proof of Lemma~\ref{lem:variance}]
Let $C_k$ be the cost incurred from period $k$ onward. Period $k<N$ contributes
\[
c\,n_k^2+q\,x_k^2=x_{k-1}^2\bigl(c\,a_k^2+q(1-a_k)^2\bigr)=x_{k-1}^2H_k,
\]
and the final period contributes $c\,x_{N-1}^2$. Writing $C_k=x_{k-1}^2Z_k$ and using $x_k^2=x_{k-1}^2B_k$ gives $Z_k=H_k+B_kZ_{k+1}$ with $Z_N=c$, and the total cost is $C_1=X^2Z_1$. The variable $Z_{k+1}$ depends only on $a_{k+1},\dots,a_{N-1}$, which are independent of $a_k$; expanding $Z_k$ and $Z_k^2$ and taking expectations gives the two recursions. The required moments are polynomials in $m_k$ and $s$, e.g.
\begin{align*}
\E[a^4] &= m^4+6m^2s^2+3s^4,\\
\E\bigl[(1-a)^4\bigr] &= (1-m)^4+6(1-m)^2s^2+3s^4,\\
\E\bigl[a^2(1-a)^2\bigr] &= \E[a^2]-2\,\E[a^3]+\E[a^4],
\qquad\text{with}\qquad \E[a^3]=m^3+3ms^2.
\end{align*}
With price noise, the extra term $-\sum_k\sigma\sqrt\tau\,\xi_kx_k$ has mean zero, is uncorrelated with the cost because the $\xi_k$ are independent of the policy noise, and has variance $\sigma^2\tau\sum_k\E[x_k^2]$. We verified the recursion against $4\times10^5$-rollout Monte Carlo on random policies, with and without price noise.
\end{proof}

\section{Testbed details}

\begin{table}[H]
\centering
\small
\caption{The 16 fixed orders (seed 777). $\sigma_r$ is evaluated at $\tstar$ under $\phi_\kappa$; the $\phi_1$ values appear in Table~\ref{tab:perinst}.}
\label{tab:instances}
\begin{tabular}{@{}rcccccc@{}}
\toprule
Order & $X$ & $\sigma$ & $\lambda$ & $\eta$ & $\kappa$ & $\sigma_r$ ($\phi_\kappa$) \\
\midrule
0 & 1.417 & 0.123 & 0.184 & 0.0257 & 0.330 & 0.0079 \\
1 & 1.074 & 0.566 & 0.213 & 0.0209 & 1.806 & 0.0034 \\
2 & 1.400 & 0.311 & 0.419 & 0.0800 & 0.711 & 0.0230 \\
3 & 1.945 & 0.117 & 0.185 & 0.0118 & 0.464 & 0.0068 \\
4 & 0.794 & 0.210 & 0.207 & 0.0639 & 0.378 & 0.0062 \\
5 & 1.006 & 0.345 & 0.122 & 0.0593 & 0.495 & 0.0090 \\
6 & 1.353 & 0.262 & 0.500 & 0.0786 & 0.660 & 0.0210 \\
7 & 1.309 & 0.152 & 0.167 & 0.0520 & 0.272 & 0.0136 \\
8 & 1.604 & 0.513 & 0.204 & 0.0576 & 0.967 & 0.0215 \\
9 & 1.146 & 0.164 & 3.304 & 0.0672 & 1.150 & 0.0126 \\
10 & 0.586 & 0.200 & 0.286 & 0.0548 & 0.457 & 0.0028 \\
11 & 0.749 & 0.185 & 0.842 & 0.0437 & 0.812 & 0.0036 \\
12 & 1.636 & 0.546 & 2.414 & 0.0281 & 5.049 & 0.0086 \\
13 & 1.520 & 0.469 & 2.451 & 0.0641 & 2.901 & 0.0191 \\
14 & 1.552 & 0.489 & 4.976 & 0.0281 & 6.483 & 0.0080 \\
15 & 0.658 & 0.137 & 5.085 & 0.0225 & 2.062 & 0.0014 \\
\bottomrule
\end{tabular}
\end{table}

\begin{table}[H]
\centering
\small
\caption{Testbed verification (all tests pass).}
\label{tab:tests}
\begin{tabular}{@{}p{6.4cm}p{2.3cm}p{3.6cm}@{}}
\toprule
Test & Tolerance & Measured \\
\midrule
Exact objective vs Monte Carlo ($10^5$ rollouts; 5 orders $\times$ 3 $\theta$) & $|\Delta|\le 3$ SE & max $1.46$ SE \\
Analytic schedule vs optimized free schedule & rel.\ gap $\le 10^{-6}$ & $-1.2\times10^{-11}$ \\
Autograd vs finite differences & rtol $10^{-4}$ & max rel.\ err.\ $2.9\times10^{-10}$ \\
Exact reward variance (Lemma~\ref{lem:variance}) vs Monte Carlo ($10^5$ rollouts) & $|\Delta|\le 3$ SE & max rel.\ err.\ $1.35\%$ \\
Dr.~GRPO $=\tfrac{G-1}{G}\,$RLOO advantage & rtol $10^{-10}$ & max abs.\ diff.\ $4.4\times10^{-16}$ \\
RLOO mean gradient ($G=4000$) vs exact $\nabla\sum_i J_i$ & rel.\ err.\ $<0.1$ & $0.019$ \\
GRPO mean gradient ($G=4000$) vs $\sum_i\nabla J_i/\sigma_i$ & cosine $>0.9$ & $1.0000$ \\
\bottomrule
\end{tabular}
\end{table}

\section{Parameter distances}

\begin{table}[H]
\centering
\small
\caption{Mean distance of trained endpoints (3 seeds) to $\tstar$ and $\gstar$ (exact-variance $\gstar$). Seed standard deviations are 0.01-0.24 (largest at $G=4$), comparable to the differences between columns, so we use regret as the primary metric. Under $\phi_\kappa$ the parameter gap (0.018) lies along a nearly flat direction: $\gstar$ and $\tstar$ have essentially equal regret.}
\label{tab:dist}
\begin{tabular}{@{}llcccc@{}}
\toprule
& & \multicolumn{2}{c}{$G=4$} & \multicolumn{2}{c}{$G=16$} \\
\cmidrule(lr){3-4}\cmidrule(l){5-6}
Features & Estimator & to $\tstar$ & to $\gstar$ & to $\tstar$ & to $\gstar$ \\
\midrule
\multirow{3}{*}{$\phi_\kappa$ (gap 0.018)} & RLOO & 0.108 & 0.104 & 0.034 & 0.031 \\
 & Dr.~GRPO & 0.101 & 0.102 & 0.034 & 0.042 \\
 & GRPO & 0.146 & 0.140 & 0.030 & 0.025 \\
\midrule
\multirow{3}{*}{$\phi_1$ (gap 0.027)} & RLOO & 0.162 & 0.154 & 0.060 & 0.054 \\
 & Dr.~GRPO & 0.270 & 0.272 & 0.039 & 0.051 \\
 & GRPO & 0.104 & 0.100 & 0.052 & 0.044 \\
\midrule
\multirow{3}{*}{$\phi_2$ (gap 0.027)} & RLOO & 0.079 & 0.092 & 0.031 & 0.039 \\
 & Dr.~GRPO & 0.122 & 0.140 & 0.038 & 0.046 \\
 & GRPO & 0.074 & 0.081 & 0.040 & 0.033 \\
\bottomrule
\end{tabular}
\end{table}

\section{MLP learning-rate sweep}
\label{app:mlp}
The sweep used RLOO only, with 3 seeds per rate. Median regret was $0.053$ at learning rate $0.01$, $0.054$ at $0.02$, and $0.48$ at $0.05$, where seeds ranged from $0.10$ to $0.73$. An initial 5-seed comparison at $0.05$ was inconclusive (GRPO$-$RLOO CI $[-1.07, 1.07]$) because training noise dominated. We then repeated the sweep over $\{0.005, 0.01, 0.02\}$ separately for each method (5 seeds); the best rates were $0.01$ for RLOO and GRPO and $0.02$ for Dr.~GRPO, and the 20-seed comparison in Section~\ref{sec:results} uses each method's own best rate. GRPO had fewer outlying seeds than RLOO (1/20 vs 4/20), again consistent with lower variance and higher bias.

\section{Proxy-reward exploitation (pilot)}
\label{app:goodhart}
Because the testbed provides the true objective, it can also measure how policies exploit a flawed reward. We trained against three deliberately buggy proxy rewards and evaluated with the exact objective: a weak terminal-inventory penalty (B1), a one-step lag in impact charges (B2), and a per-step impact cap (B3). Under B3, all seeds converge to the same exploit, selling about 95-100\% of the position in the first 5-10\% of the horizon, and final true regret is about 1.4, against 0.32 at the best checkpoint. Unlike overoptimization curves in which true reward first improves and then degrades \citep{gao2023scaling}, true regret here is lowest at initialization: the exploit is found immediately. B2 has negligible effect at magnitudes 0.3 and 0.7 and diverges clearly only at the full bug; B1 effects are small and noisy. We report this as a pilot only.

\section{Limitations in detail}
\label{app:limits}
The desk's rule is a pre-computed schedule, which is what makes the problem exactly solvable; adaptive execution would require simulated ground truth. We use linear temporary impact rather than transient impact \citep{obizhaeva2013optimal}, and the mean-variance surrogate, so costs are risk-adjusted costs in model units rather than dollars. The book has 16 synthetic orders, and absolute cost levels reflect a deliberately restricted desk model. The theory captures who pays; trained GRPO overshoots its predicted stationary point on the most urgent orders, a training-dynamics effect that the fixed-point analysis, which is accurate at $G=16$, does not model. We omit GRPO's clipping and KL terms, and the pass/fail conclusions cover only the pass rates we could train stably.

\section{The execution desk as a GRPO training problem}
\begin{table}[H]
\centering
\small
\caption{The execution desk as an exactly solvable instance of GRPO-style training.}
\label{tab:mapping}
\begin{tabular}{@{}lll@{}}
\toprule
 & Execution desk (this paper) & LLM agents (RLVR) \\
\midrule
Training instance $i$ & a client order $(X,\sigma,\lambda,\eta)$ & a research question or prompt \\
Sampled attempt & a simulated liquidation & a generated answer or program \\
Reward & minus risk-adjusted cost, Eq.~\eqref{eq:reward} & verifier score, backtest P\&L \\
Why scales differ & order size, volatility, risk aversion & task type, grader, P\&L units \\
True objective and gradient & closed form (Section~\ref{sec:testbed}) & unknown \\
Optimal policy & Almgren-Chriss, Eq.~\eqref{eq:ac} & unknown \\
\bottomrule
\end{tabular}
\end{table}

\section{Robustness details and additional figures}
\label{app:extra}

\begin{table}[H]
\centering
\small
\caption{Per-order regret with the clock-only model (mean of 5 seeds), sorted by cost volatility. Predicted difference = regret at the GRPO limit minus regret at the desk optimum.}
\label{tab:perinst}
\begin{tabular}{@{}rccccc@{}}
\toprule
Order & Urgency $\kappa$ & Cost volatility & RLOO regret & GRPO regret & Predicted difference \\
\midrule
15 & 2.06 & 0.0013 & 0.0032 & 0.0051 & $+0.0005$ \\
1 & 1.81 & 0.0034 & 0.0090 & 0.0111 & $-0.0002$ \\
10 & 0.46 & 0.0037 & 0.0123 & 0.0080 & $-0.0035$ \\
11 & 0.81 & 0.0046 & 0.0145 & 0.0101 & $-0.0039$ \\
4 & 0.38 & 0.0079 & 0.0266 & 0.0171 & $-0.0077$ \\
3 & 0.46 & 0.0086 & 0.0290 & 0.0188 & $-0.0083$ \\
0 & 0.33 & 0.0103 & 0.0343 & 0.0220 & $-0.0099$ \\
5 & 0.49 & 0.0117 & 0.0388 & 0.0253 & $-0.0111$ \\
9 & 1.15 & 0.0150 & 0.0458 & 0.0357 & $-0.0108$ \\
7 & 0.27 & 0.0175 & 0.0598 & 0.0382 & $-0.0173$ \\
13 & 2.90 & 0.0226 & 0.0449 & \textbf{0.1367} & $+0.0431$ \\
8 & 0.97 & 0.0265 & 0.0830 & 0.0601 & $-0.0214$ \\
6 & 0.66 & 0.0272 & 0.0893 & 0.0597 & $-0.0250$ \\
2 & 0.71 & 0.0295 & 0.0960 & 0.0649 & $-0.0266$ \\
12 & 5.05 & 0.0438 & 0.0970 & \textbf{0.2773} & $+0.0970$ \\
14 & 6.48 & 0.0712 & 0.1946 & \textbf{0.4740} & $+0.1531$ \\
\bottomrule
\end{tabular}
\end{table}

\begin{table}[H]
\centering
\small
\caption{Robustness of the effect.}
\label{tab:robust}
\begin{tabular}{@{}p{4.4cm}p{1.8cm}p{6.3cm}@{}}
\toprule
Variation & Effect present? & Evidence \\
\midrule
Raw-characteristics model & Yes & GRPO ends nearer the GRPO limit, RLOO nearer the desk optimum. \\
Neural-network rule (20 seeds, tuned per method) & Yes & Median regret $0.062$ vs $0.053$ (RLOO); CI of difference $[0.005, 0.012]$. \\
Training trajectories & Weak & GRPO ends slightly nearer the GRPO limit (parameter distance $0.028$ vs $0.033$). \\
Few simulations per order ($G=4$) & Unresolved & Seed-to-seed noise exceeds the predicted effect. \\
Market price noise in the reward & Smaller & Predicted book cost $+2.6\%$; trained $+2.1\%$ $[-1.1, 5.5]$ (10 seeds). \\
Pass/fail execution benchmarks & Almost none & Weight spread $\le3.2\times$ (vs $55\times$); gaps near zero. \\
\bottomrule
\end{tabular}
\end{table}

\paragraph{Raw-characteristics model.} With $\phi_2$ (3 seeds), GRPO's endpoints at $G=16$ lie closer to the GRPO limit than to the desk optimum ($0.033$ versus $0.040$ in parameter distance), while RLOO's and Dr.~GRPO's lie closer to the desk optimum (Table~\ref{tab:dist}).

\paragraph{Market noise.} With price noise in the reward, the GRPO limit has regret $0.0563$ against $0.0515$ at the desk optimum, a predicted book-cost increase of $2.6\%$. A first 5-seed run did not converge (RLOO $0.082$). With 10 seeds, 3{,}000 steps and a learning rate of $0.01$ chosen using RLOO only, trained regrets are RLOO $0.0614$ $[0.0568, 0.0660]$, Dr.~GRPO $0.0592$ $[0.0550, 0.0633]$ and GRPO $0.0655$ $[0.0571, 0.0739]$; RLOO still stops short of the desk optimum, a residual we attribute to the noisier gradient. The total-book cost increase of GRPO over RLOO is $+2.1\%$ $[-1.1, 5.5]$.

\paragraph{Finite group size.} We located the stationary point of GRPO's \emph{expected} update at finite $G$ by averaging the estimator over 2{,}000 groups per order with common random numbers and solving for its root. At $G=16$ it lies $2.3\times10^{-4}$ from the large-$G$ limit $\gstar$, with regret $0.0609$; at $G=4$ the distance is $0.0062$, with regret $0.0613$.

\begin{figure}[H]
\centering
\includegraphics[width=0.8\linewidth]{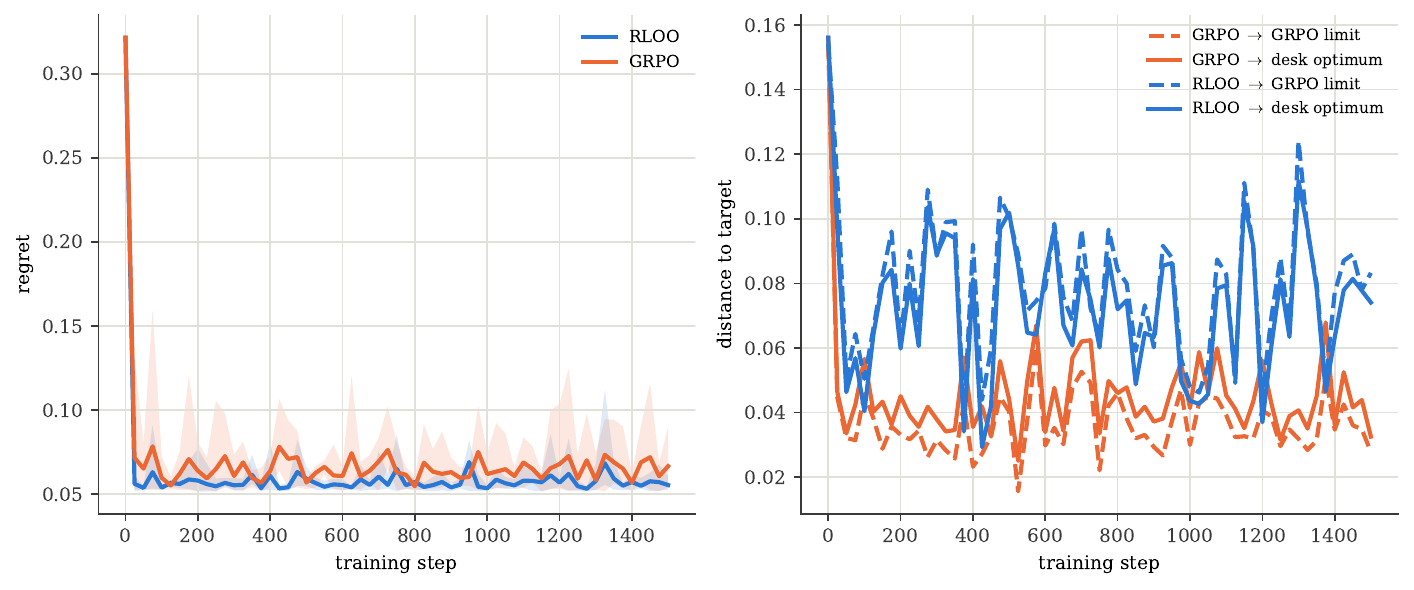}
\caption{Training trajectories with the clock-only model (5 seeds): regret and distance to the desk optimum and the GRPO limit.}
\label{fig:traj}
\end{figure}

\paragraph{Training trajectories.} Final parameter distances: GRPO $0.028$ to the GRPO limit versus $0.033$ to the desk optimum; RLOO $0.083$ versus $0.074$ (Figure~\ref{fig:traj}). This is consistent with the GRPO limit being attracting, which we do not prove.

\begin{table}[H]
\centering
\small
\caption{Pass/fail benchmarks, $r=\mathbb 1[\text{cost}\le(1+\delta)\times\text{ideal cost}]$ (clock-only model, $G=16$, 5 seeds). Pass rates, and hence GRPO's weights $1/\sqrt{p_i(1-p_i)}$, are computed from the exact mean and volatility of each order's cost using a normal approximation. Base-run regret: RLOO $0.072$ [$0.056$, $0.089$], Dr.~GRPO $0.080$ [$0.060$, $0.101$], GRPO $0.070$ [$0.052$, $0.088$].}
\label{tab:binary}
\resizebox{\linewidth}{!}{%
\begin{tabular}{@{}lccccc@{}}
\toprule
Run & $\delta$ & Lowest pass rate & Weight spread & Predicted gap & Realized GRPO$-$RLOO \\
\midrule
Base & 1.875 & 0.36 (pooled) & - & $\approx 0$ & $-0.002$ (n.s.; regrets in caption) \\
Tolerance 1 & 2.318 & 0.307 & 1.32$\times$ & $\approx 0$ & $-0.0025$ [$-0.012$, $0.007$] \\
Tolerance 2 & 1.840 & 0.103 & 1.64$\times$ & $\approx 0$ & $\phantom{-}0.0038$ [$-0.023$, $0.031$] \\
Tolerance 3 & 1.461 & 0.025 & 3.18$\times$ & $\approx 0$ & $-1.19$ [$-4.46$, $2.08$] (unstable) \\
\bottomrule
\end{tabular}}
\end{table}

\begin{figure}[H]
\centering
\begin{minipage}[t]{0.48\linewidth}
\centering
\includegraphics[width=\linewidth]{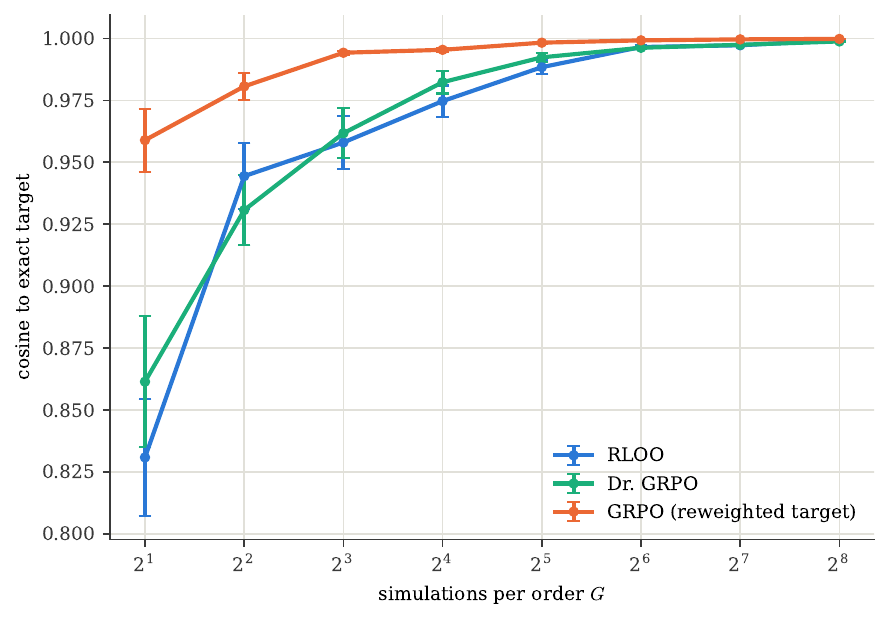}
\caption{Accuracy of each method's update relative to its own large-$G$ target. GRPO's is the least noisy.}
\label{fig:cos}
\end{minipage}\hfill
\begin{minipage}[t]{0.48\linewidth}
\centering
\includegraphics[width=\linewidth]{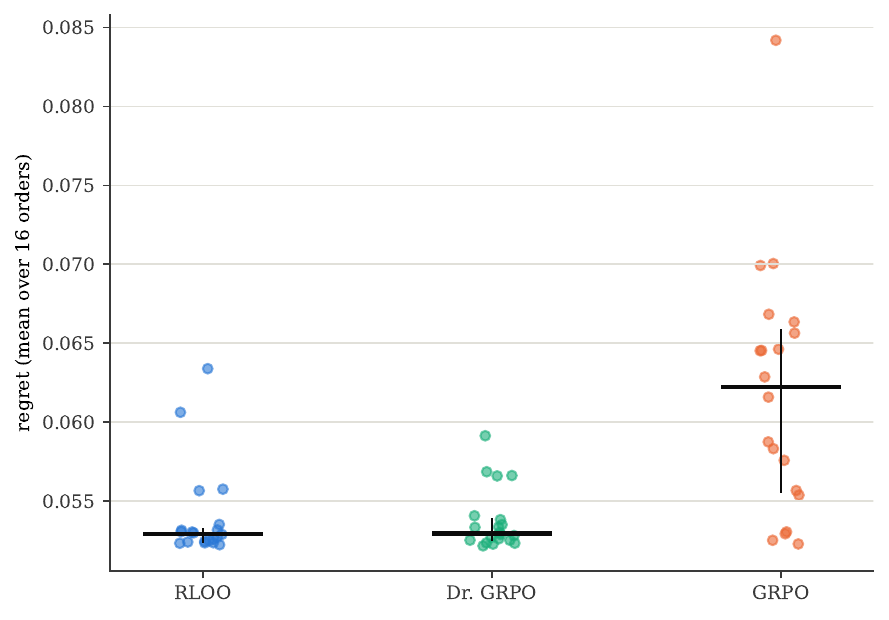}
\caption{Neural-network rule, regret per seed (20 seeds, each method at its best learning rate). Bars: median and IQR.}
\label{fig:mlp}
\end{minipage}
\end{figure}

\end{document}